\documentclass[aps,prb,reprint,amsmath,amssymb,floatfix,nofootinbib]{revtex4-2}
\usepackage{graphicx,booktabs}
\usepackage[hidelinks]{hyperref}

\begin{document}

\title{High-density constraints on the exchange-correlation functional of the two-dimensional electron gas from Mellin analysis}
\author{Fumihiro Imoto}
\email{fumihiro.imo@gmail.com}
\noaffiliation

\begin{abstract}
The high-density expansion of the correlation energy per electron of the unpolarized two-dimensional electron gas contains a term $b\,r_s^2\log r_s$, where $r_s$ is the Wigner--Seitz radius. A Mellin analysis of the ring series with one first-order exchange polarization insertion gave the contribution $b_{\rm M}=-0.0877$ Ha to $b$ in closed form. We reproduce this value to within $10^{-28}$ Ha by direct integration over two angles on the Fermi circle and the frequency. To test a value of $b$ at finite density, we combine the energies at $r_s$, $2r_s$, and $4r_s$ so that the unknown terms proportional to $r_s$ and $r_s^2$ cancel. The resulting estimate of $b$ is an average, with positive weights, of the corresponding estimate from the correlation potential, which is in turn an average of the estimate from the inverse compressibility. We construct two extensions of the interpolation of Attaccalite \textit{et al.}, one with $b=b_{\rm M}$ and one with the original $b=-0.0572$ Ha. They differ by at most $28\,\mu\mathrm{Ha}$ per electron for $r_s\geq1$ and by $226\,\mu\mathrm{Ha}$ near $r_s=0.20$. At $r_s=0.20$ the three estimates of $b$ for the two extensions are still ordered oppositely to their high-density limits. For a fixed uncertainty in $b$, the errors allowed in the energy and in the compressibility ratio scale as $r_s^2$ and $r_s^4$, respectively. For a Gaussian density the term $b\,r_s^2\log r_s$ contributes $-b s^2\log^2 s$ to the correlation energy per electron in the local-density approximation, where $s$ is the value of $r_s$ at the center.
\end{abstract}
\maketitle

\section{Introduction}

The interpolation of Attaccalite, Moroni, Gori-Giorgi, and Bachelet (AMGB)~\cite{attaccalite} joins quantum Monte Carlo (QMC) energies of the two-dimensional electron gas to the high-density expansion of the correlation energy. It reproduces the leading term of this expansion and the first correction, which is proportional to $r_s\log r_s$~\cite{rajagopal,seidl,loos2d}. Here $r_s$ is the Wigner--Seitz radius. The density derivatives of this interpolation determine the correlation potential of the local-density approximation (LDA) and the correlation contribution to the compressibility~\cite{davoudi,landau}.

Beyond these two terms the high-density expansion contains a term linear in $r_s$, whose coefficient is unknown, and a term $b\,r_s^2\log r_s$. A Mellin analysis gives a contribution $b_{\rm M}$ to $b$ in closed form~\cite{imotoMellin}. This contribution comes from the ring series in which one bubble is replaced by the first-order exchange polarization, that is, by the exchange vertex correction and the two Fock self-energy insertions. The AMGB interpolation has a different coefficient of $r_s^2\log r_s$.

Terms beyond the first correction are under active study. For the three-dimensional gas, Marques, Pires, and Pittalis evaluated contributions to the coefficient of $r_s$ and to the terms of order $r_s^2$, which include a term $r_s^2\log^2 r_s$~\cite{marques}. They found that diffusion Monte Carlo energies at $r_s=0.5$ do not distinguish two estimates of the coefficient of $r_s$. For the two-dimensional gas, Das Sarma calculated the first-order self-energy and vertex corrections to the static polarization and compared the resulting compressibility with that of the AMGB interpolation~\cite{dassarma}. Here we ask which data could test a coefficient of order $r_s^2$ in two dimensions.

A value of $b$ cannot be tested directly against energies at finite density, because the linear term with its unknown coefficient precedes $b\,r_s^2\log r_s$ in the expansion. A change of $10^{-3}$ Ha in the coefficient of the linear term changes that term at $r_s=0.2$ by $200\,\mu\mathrm{Ha}$ per electron. This change is comparable to the largest difference between the two extensions of the AMGB interpolation constructed in Sec.~\ref{sec:models}.

We eliminate the linear term by combining the energy, the correlation potential, or the compressibility at different densities. We then determine how precisely these quantities must be known to resolve $b$, both in the density range of recent QMC data~\cite{adv,yang,gg} and at higher densities~\cite{frg}. The identities derived below and the scaling of the required precision hold for any value of $b$. The numerical examples use $b_{\rm M}$ as a candidate value. Section~\ref{sec:mellin} defines the expansion and reproduces $b_{\rm M}$ by direct integration. Section~\ref{sec:estimators} introduces three finite-density estimates of $b$ and the identities that relate them. Section~\ref{sec:models} constructs two extensions of the AMGB interpolation and compares them with QMC energies. Section~\ref{sec:resolve} gives the densities and the precision at which the two extensions and the value of $b$ can be resolved.

\section{High-density expansion and the exchange-polarization contribution}
\label{sec:mellin}

We consider the unpolarized two-dimensional electron gas at zero temperature with a uniform neutralizing background and use Hartree atomic units. For areal density $n$ the Wigner--Seitz radius is $r_s=(\pi n)^{-1/2}$, which we abbreviate as $r$ below. The exchange-correlation energy per electron is $-4\sqrt{2}/(3\pi r)+\epsilon_{\rm c}(r)$. We leave the exchange term unchanged throughout, and for the correlation energy $\epsilon_{\rm c}$ we consider the expansion
\begin{align}
 \epsilon_{\rm c}(r)={}&a_0+a_{1\ell}r\log r+a_1r \nonumber\\
 &+b r^2\log r+a_2r^2+o(r^2)
 \label{eq:exp}
\end{align}
as $r\to0$. The leading coefficients are~\cite{seidl,loos2d}
\begin{align}
 a_0&=\log 2-1+\beta(2)-8\beta(4)/\pi^2,\nonumber\\
 a_{1\ell}&=-\sqrt{2}\,[10/(3\pi)-1],
 \label{eq:input}
\end{align}
where $\beta(s)=\sum_{j=0}^{\infty}(-1)^j/(2j+1)^s$ is the Dirichlet beta function. The coefficient $a_1$ has not been evaluated~\cite{loosreview}, and $a_2$ is also unknown. Equation~\eqref{eq:exp} assumes that the term of order $r^2$ has a definite coefficient $a_2$, and Sec.~\ref{sec:estimators} states which results require this assumption. Equation~\eqref{eq:exp} also assumes that no term proportional to $r^2\log^2r$ is present, which we discuss after Eq.~\eqref{eq:bm}.

The term $b\,r^2\log r$ arises as follows~\cite{imotoMellin}. Let $q$ be the momentum transfer in units of the Fermi wave number $k_{\rm F}$, and let $i\omega$ be the imaginary frequency. With the Fermi velocity $v_{\rm F}$ we define the scaled frequency $z=|\omega|/(v_{\rm F}k_{\rm F}q)$ and put $h=1-z/\sqrt{1+z^2}$ and $x=\sqrt{2}\,rh$. Here $h$ is the long-wavelength form of the Lindhard function at fixed $z$, and $1/(1+x/q)$ is the screening factor of the ring series. In the long-wavelength limit the exchange vertex correction and the two Fock self-energy insertions together give a \textit{radial kernel} proportional to $q$~\cite{imotoMellin}. The radial kernel is the factor in the energy per unit momentum transfer that is fixed by the diagram, and the screening factor multiplies it. The expansion of the screening factor in powers of $x/q$ contains the term $x^2/q^2$. The product of this term with the radial kernel is proportional to $x^2\,\mathrm dq/q$, and its integral over $q$ produces the factor $\log x$. With a fixed cutoff $\Lambda>0$ the complete radial integral is
\begin{equation}
 \int_0^\Lambda q\left(\frac{1}{1+x/q}-1\right)\mathrm dq
 =-\Lambda x+x^2\log\frac{\Lambda+x}{x},
 \label{eq:radial}
\end{equation}
and the coefficient of $x^2\log x$ does not depend on $\Lambda$. In the Mellin representation of Ref.~\cite{imotoMellin}, the radial kernel and the screening factor each supply a simple pole at the value $s=2$ of the Mellin variable $s$.

The radial integral in Eq.~\eqref{eq:radial} enters the energy per electron, in Ha, with the weight $R_2(z)\,\mathrm dz/\pi$ for $z\geq0$, where $R_2$ is the first-order exchange polarization at long wavelength in dimensionless form~\cite{imotoMellin}. Because $x^2\log x=2h^2r^2[\log r+\log(\sqrt{2}\,h)]$, the resulting coefficient of $r^2\log r$ [Eqs.~(38) and (39) of Ref.~\cite{imotoMellin}] is
\begin{align}
 b_{\rm M}&=-\frac{2}{\pi}\int_0^\infty h^2 R_2(z)\,\mathrm dz \nonumber\\
 &=\frac{7+4\log 2}{2\pi}-\frac{80}{9\pi^2}
      -\frac{8\beta(2)}{\pi^2}\nonumber\\
 &=-0.0877306869604\ldots .
 \label{eq:bm}
\end{align}

Identifying $b_{\rm M}$ with the full coefficient $b$ requires hypotheses (H1) and (H2) of Sec.~3.1 of Ref.~\cite{imotoMellin}. They concern uniform bounds on symmetrized fermion loops and an expansion of the proper polarization with an integrable remainder. The bounds are assumed to extend to regions of nearly collinear momenta and to regions that combine momentum transfers of the order of the screening wave number with those of the order of $k_{\rm F}$. We do not examine these hypotheses here and treat $b_{\rm M}$ as a candidate value of $b$.

The same hypotheses bear on the absence of a term proportional to $r^2\log^2r$ from Eq.~\eqref{eq:exp}. In three dimensions such a term is present at order $r_s^2$. It arises from a factor $\log q$ in the second-order polarization and from a term of order $q^2\log q$ in the first-order exchange polarization~\cite{marques}. In two dimensions the order counting of Ref.~\cite{imotoMellin} places the corresponding contributions at orders $r^3$ and $r^4$. The exchange vertex correction and the Fock self-energy insertions each contribute a term proportional to $r^2\log^2r$, and these terms cancel in their sum~\cite{imotoMellin}. Under (H1) and (H2) no other term of this form arises at order $r^2$. Section~\ref{sec:estimators} shows how such a term would appear in the estimates of $b$.

Reference~\cite{imotoMellin} evaluated the two angular integrals in $R_2$ through a Fourier sum and compared the result with a direct quadrature at three values of $z$. We extend this check to $b_{\rm M}$ by two direct integrations that start from Eq.~(33) of Ref.~\cite{imotoMellin} and do not use the sum. Let $\theta$ and $\theta'$ be the angles of two points on the Fermi circle. We write $X=\cos\theta$, $X'=\cos\theta'$, and $f(X)=(iz-X)^{-1}$, and we denote by $\ell=2|\sin[(\theta-\theta')/2]|$ the distance between the two points in units of $k_{\rm F}$. Then
\begin{align}
 R_2={}&-\frac12\int_0^{2\pi}\!\frac{\mathrm d\theta}{2\pi}
 \int_0^{2\pi}\!\frac{\mathrm d\theta'}{2\pi}\,
 \frac{XX'}{\ell}\nonumber\\
 &\times{\rm Re}\{[f(X)-f(X')]^2\}.
 \label{eq:angle}
\end{align}

In the first integration we evaluate Eq.~\eqref{eq:angle} and the integral over $z$ in Eq.~\eqref{eq:bm} as one three-dimensional quadrature. The identity $f(X)-f(X')=(X-X')f(X)f(X')$ cancels the singularity of $1/\ell$ at coincident angles. For $z>0$ we reflect both angles into $[0,\pi]$, average over the reflected directions, and change variables to $u=\tan(\pi/4-\theta/2)$ and $u'=\tan(\pi/4-\theta'/2)$. The functions $f(X)$ and $f(X')$ are largest where $u$, $u'$, and $z$ approach zero together. To resolve this region we divide the domain $z<1$ into subdomains according to the order of $|u|$, $|u'|$, and $z$, and we use $1/z$ as the integration variable for $z>1$.

In the second integration we hold the relative angle $\theta-\theta'=2\eta$ fixed and integrate first over the common rotation $\phi$, with $\theta=\phi+\eta$ and $\theta'=\phi-\eta$. We write $a=z/\sqrt{1+z^2}$, $P=iz-X$, and $P'=iz-X'$. The Feynman parametrization $1/(PP')=\int_0^1[\lambda P+(1-\lambda)P']^{-2}\,\mathrm d\lambda$ gives
\begin{align}
 \int_0^{2\pi}\! f(X)f(X')\,\frac{\mathrm d\phi}{2\pi}
 &=-\int_0^1\frac{z\,\mathrm d\lambda}
 {[1+z^2-4\lambda(1-\lambda)\sin^2\eta]^{3/2}}
 \nonumber\\
 &=-\frac{a}{z^2+\cos^2\eta}.
\end{align}
Using $Xf(X)=izf(X)-1$ and $\int_0^{2\pi}X^2f(X)^2\,\mathrm d\phi/(2\pi)=1-2a+a^3$, we obtain, with $y=\cos\eta$,
\begin{equation}
 R_2=\frac{2}{\pi}\int_0^1\left[1-2a+a^3+
                   \frac{a^3}{2(z^2+y^2)}\right]\mathrm dy .
 \label{eq:relative}
\end{equation}

\begin{figure}[tb]
\centering
\includegraphics[width=.96\columnwidth]{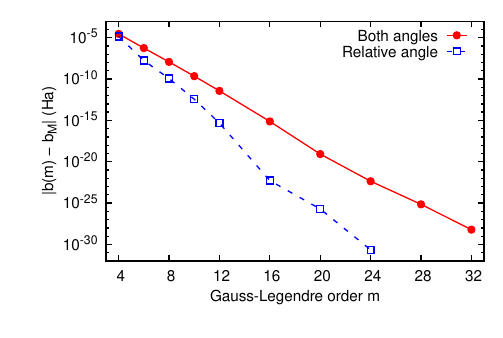}
\caption{Convergence of the two direct integrations of Sec.~\ref{sec:mellin}. The absolute difference $|b(m)-b_{\rm M}|$ is shown as a function of the number $m$ of Gauss--Legendre nodes per coordinate in each subdomain. Here $b(m)$ is the numerical value of the first line of Eq.~\eqref{eq:bm}, and $b_{\rm M}$ is its closed form. Filled red circles joined by a solid line (Both angles): $R_2$ from Eq.~\eqref{eq:angle}, integrated over both angles and $z$. Open blue squares joined by a dashed line (Relative angle): $R_2$ from Eq.~\eqref{eq:relative}, integrated over $y$ and $z$. The second calculation is shown for $m\leq24$.}
\label{fig:angle}
\end{figure}

Both integrations insert $R_2$ into the first line of Eq.~\eqref{eq:bm}. With $m$ Gauss--Legendre nodes per coordinate in each subdomain they give a numerical value $b(m)$, which Fig.~\ref{fig:angle} compares with the closed form $b_{\rm M}$. For $m=32$ the three-dimensional integral based on Eq.~\eqref{eq:angle} differs from $b_{\rm M}$ by $6.2\times10^{-29}$ Ha, and the two-dimensional integral based on Eq.~\eqref{eq:relative} converges faster with $m$.

\section{Finite-density estimates of \texorpdfstring{$b$}{b}}
\label{sec:estimators}

The estimates use the correlation energy, the correlation potential, and the compressibility. Let $D=r\,\mathrm d/\mathrm dr$. The correlation contribution $v_{\rm c}$ to the chemical potential and its derivative $q_{\rm c}$ with respect to $\log n$ are
\begin{align}
 v_{\rm c}&=\partial_n(n\epsilon_{\rm c})=(1-D/2)\epsilon_{\rm c},\nonumber\\
 q_{\rm c}&=n\partial_n v_{\rm c}=-Dv_{\rm c}/2.
 \label{eq:local}
\end{align}
In the LDA, $v_{\rm c}$ is also the correlation potential, the functional derivative of $\int n(\mathbf x)\epsilon_{\rm c}[r(\mathbf x)]\,\mathrm d^2x$ with respect to $n(\mathbf x)$. The ratio of the compressibility of the ideal gas to that of the interacting gas is $U=(\partial_n\mu)/\pi$, where the chemical potential $\mu$ contains the kinetic, exchange, and correlation contributions~\cite{landau}. Hence
\begin{equation}
 U=1-\sqrt{2}\,r/\pi+r^2 q_{\rm c}.
 \label{eq:ratio}
\end{equation}
Since $q_{\rm c}$ is of order $r\log r$, correlation enters $U$ at order $r^3\log r$~\cite{dassarma}.

A combination of the energies at $r$ and $2r$ removes the unknown linear term. We subtract the two known terms from $\epsilon_{\rm c}$ and define
\begin{align}
 Y(r)&=\epsilon_{\rm c}(r)-a_0-a_{1\ell}r\log r,\nonumber\\
 Z(r)&=\frac{Y(2r)-2Y(r)}{r^2}.
 \label{eq:z}
\end{align}
The term $a_1r$ cancels in $Z$, and the term $a_2r^2$ contributes only the constant $2a_2$, which a second difference removes. With $L_2=\log 2$ we define
\begin{align}
 B_E(r)&=\frac{Z(2r)-Z(r)}{2L_2}\nonumber\\
 &=\frac{Y(4r)-6Y(2r)+8Y(r)}{8r^2 L_2},\label{eq:be}\\
 B_v(r)&=\frac{2v_{\rm c}(r)-v_{\rm c}(2r)-a_0+a_{1\ell}rL_2}{r^2},
 \label{eq:bv}\\
 B_\kappa(r)&=\frac{q_{\rm c}(2r)-2q_{\rm c}(r)+a_{1\ell}rL_2/2}{r^2}.
 \label{eq:bk}
\end{align}
We call $B_E$, $B_v$, and $B_\kappa$ the \textit{finite-density estimates} of $b$ from the energy, the correlation potential, and the compressibility. The estimate $B_E$ uses the energy at $r$, $2r$, and $4r$, whereas $B_v$ and $B_\kappa$ use $v_{\rm c}$ and $q_{\rm c}$ at $r$ and $2r$. The weights 1, $-6$, and 8 in Eq.~\eqref{eq:be} are those of a Richardson elimination of the terms proportional to $r$ and $r^2$~\cite{sidi}. Equation~\eqref{eq:exp} gives $Z=2b\log r+4bL_2+2a_2+o(1)$, so $B_E$ tends to $b$ as $r\to0$. If Eq.~\eqref{eq:exp} contained a term $b_2r^2\log^2r$, $B_E$ would instead behave as $b+b_2(2\log r+5L_2)$. A linear dependence of $B_E$ on $\log r$ at high density would therefore indicate such a term. The estimates $B_v$ and $B_\kappa$ have the same limit if the remainder in Eq.~\eqref{eq:exp} stays $o(r^2)$ after one and two applications of $D$, respectively.

\paragraph*{A weaker assumption on the remainder.}
An average of $B_E$ over successive densities converges to $b$ without a definite coefficient $a_2$. Suppose only that the remainder after $b\,r^2\log r$ in Eq.~\eqref{eq:exp} is bounded in magnitude by $C_0 r^2$ for $0<r\leq 2r_0$. This condition allows a coefficient of $r^2$ that is bounded but oscillates as $r\to0$. For $r_j=2^{-j}r_0$ the sum of $J$ successive estimates telescopes, and their average is
\begin{equation}
 \frac{1}{J}\sum_{j=1}^J B_E(r_j)
 =\frac{Z(r_0)-Z(r_J)}{2J L_2}.
 \label{eq:weak}
\end{equation}
The remainder contributes at most $6C_0$ in magnitude to each $Z$, so for exact energies the average differs from $b$ by at most $6C_0/(J L_2)$. The smallest value of $r$ in the average, $r_J$, decreases exponentially with $J$. Because $Z(r_J)$ contains the factor $r_J^{-2}$, the precision required of the energies also increases exponentially with $J$.

\paragraph*{Finite-density identities.}
The three estimates are related by identities that hold at every $r$ and for any value of $b$. Differentiating $Z$ with respect to $\log r$ and using Eq.~\eqref{eq:local}, we obtain $B_v=DZ/2$ and $B_\kappa=B_v+DB_v/2$. Integrating these two relations yields
\begin{align}
 B_E(r)&=\frac{1}{L_2}\int_r^{2r} B_v(s)\,\frac{\mathrm ds}{s},
 \label{eq:av1}\\
 B_v(r)&=\frac{2}{r^2}\int_0^r s B_\kappa(s)\,\mathrm ds .
 \label{eq:av2}
\end{align}
Equation~\eqref{eq:av2} uses $\lim_{s\to0} v_{\rm c}(s)=a_0$. In each identity the weight, $\mathrm ds/(sL_2)$ or $2s\,\mathrm ds/r^2$, is positive and integrates to unity. The energy estimate at $r$ is therefore an average of the potential estimate over the interval from $r$ to $2r$, and the potential estimate at $r$ is an average of the compressibility estimate over all higher densities. For example, if $B_\kappa$ stays within $\delta$ of $b$ for $0<s\leq 2r$, then $|B_E(r)-b|\leq\delta$. For an energy expression whose limit $v_{\rm c}(0)$ differs from $a_0$ by a constant $\delta_0$, the right-hand side of Eq.~\eqref{eq:av2} acquires the boundary term $\delta_0/r^2$.

\paragraph*{Nonuniqueness at finitely many densities.}
Exact values of $\epsilon_{\rm c}$, $v_{\rm c}$, and $q_{\rm c}$ at finitely many densities do not determine $b$. To show this, let $w=(1+2r)^{-1/2}$ and $t=1-w$, and let $t_i=t(r_i)$ for a finite set of values $r_i>0$. Adding
\begin{equation}
 \eta\,w^4t^2\log t\,\prod_i(1-t/t_i)^3
 \label{eq:null}
\end{equation}
to $\epsilon_{\rm c}$ shifts $b$ by $\eta$, since $t=r+O(r^2)$. The triple zeros at $t=t_i$ leave $\epsilon_{\rm c}$, $v_{\rm c}$, and $q_{\rm c}$ unchanged at every $r_i$, and the added term is $O(r^{-5/2})$ at low density.

\section{Two extensions of the AMGB interpolation}
\label{sec:models}

The AMGB correlation energy of the unpolarized gas is~\cite{attaccalite}
\begin{align}
 Q(r)&=Er+Fr^{3/2}+Gr^2+Hr^3,\nonumber\\
 \epsilon_{\rm A}&=A+(Br+Cr^2-AHr^3)\log(1+1/Q),
 \label{eq:amgb}
\end{align}
with $A=-0.1925$, $B=0.0863136$, $C=0.0572384$, $E=1.0022$, $F=-0.02069$, $G=0.33997$, and $H=0.01747$. The parameters $A$ and $B$ are $a_0$ and $-a_{1\ell}$ rounded to four and six significant figures. At small $r$,
\begin{align}
 \epsilon_{\rm A}={}&A-Br\log r-Br\log E \nonumber\\
 &-\frac{BF}{E}r^{3/2}-Cr^2\log r+O(r^2).
 \label{eq:aseries}
\end{align}
Thus AMGB has $b=-C$, and it contains a term in $r^{3/2}$ that is absent from Eq.~\eqref{eq:exp}. Even with $A$ and $B$ replaced by $a_0$ and $-a_{1\ell}$, the $r^{3/2}$ term alone contributes $-3.12\times10^{-4}r^{-1/2}$ Ha to $B_E$, which diverges as $r\to0$. We do not change $C$ itself, because $C$ also enters the coefficient $(C+AG)/H$ of $1/r$ at low density. Yang \textit{et al.} refitted the same functional form to their QMC energies. With $A=-0.1912$ fixed by their perturbative value of the high-density limit, they obtained $C=0.0387$ (Table~A2 of Ref.~\cite{yang}). The coefficient of $r^2\log r$ is thus $-0.0387$ Ha in their fit, $-0.0572$ Ha in AMGB, and $-0.0877$ Ha for $b=b_{\rm M}$.

We first construct a reference expression that has the exact coefficients $a_0$ and $a_{1\ell}$ and no $r^{3/2}$ term. With $w=(1+2r)^{-1/2}$ and $t=1-w$ as in Sec.~\ref{sec:estimators}, and with $L=-\log t$, we define
\begin{align}
 \epsilon_{\rm R}={}&\epsilon_{\rm A}+w^5\bigg[(a_0-A)(1+5t)
   +\frac{BF}{E}t^{3/2}\nonumber\\
 &\hspace{14mm}-(a_{1\ell}+B)t(1+13t/2)L\bigg].
 \label{eq:ref}
\end{align}
Since $t=r-3r^2/2+O(r^3)$, we have $w^5(1+5t)=1+O(r^2)$ and $w^5t(1+13t/2)=r+O(r^3)$. The added terms therefore change the first two coefficients in Eq.~\eqref{eq:aseries} to $a_0$ and $a_{1\ell}$, cancel the $r^{3/2}$ term, and leave $a_1=-B\log E$ and $b=-C$ unchanged.

The two extensions add to this reference a term of order $r^2\log r$ or a term of order $r^2$. Let $d=-(b_{\rm M}+C)>0$, let $w_1=1/\sqrt{3}$ be the value of $w$ at $r=1$, and let $k=-\log(1-w_1)/w_1$. We define
\begin{align}
 \epsilon_{\rm M}&=\epsilon_{\rm R}+d\,w^4t^2 L, \label{eq:m}\\
 \epsilon_{\rm P}&=\epsilon_{\rm R}+d\,k w^5t^2. \label{eq:p}
\end{align}
We refer to the energy expressions in Eqs.~\eqref{eq:ref}, \eqref{eq:m}, and \eqref{eq:p} as R, M, and P. The added term in M is $-d\,r^2\log r$ to leading order, so M has $b=b_{\rm M}$. The added term in P is $dk\,r^2$ to leading order, so P retains $b=-C$. The constant $k$ makes the two energies equal at $r=1$, and no QMC data enter this construction. At large $r$, $L=w+O(w^2)$, and all added terms in Eqs.~\eqref{eq:ref}--\eqref{eq:p} are $O(r^{-5/2})$, so R, M, and P preserve the low-density expansion of AMGB through order $r^{-2}$. We use M and P to test how sensitive finite-density data are to $b$. We do not propose them as parametrizations for applications, because the form of the added terms at finite density is not unique, as shown below.

\begin{figure}[tb]
\centering
\includegraphics[width=.96\columnwidth]{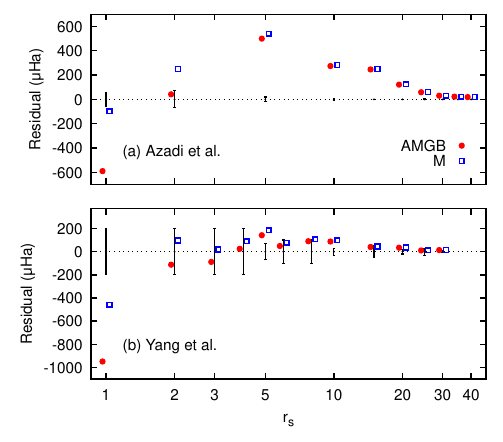}
\caption{Residuals of the correlation energy per electron, AMGB or M minus diffusion Monte Carlo, at the values of $r_s$ tabulated in (a) Table~VII of Ref.~\cite{adv} and (b) Table~A1 of Ref.~\cite{yang}. Filled red circles: AMGB, Eq.~\eqref{eq:amgb}. Open blue squares: M, Eq.~\eqref{eq:m}. At each $r_s$ the circle is displaced to the left and the square to the right. Black vertical bars centered on the dotted zero line show the reported uncertainties of the Monte Carlo energies. The residuals of P differ from those of M by at most $28\,\mu\mathrm{Ha}$ and are not shown.}
\label{fig:res}
\end{figure}

We compare AMGB, R, M, and P with QMC correlation energies of the unpolarized gas (Fig.~\ref{fig:res} and Table~\ref{tab:qmc}). For Refs.~\cite{adv,gg,dn1,dn2} we obtain $\epsilon_{\rm c}$ by subtracting the Hartree--Fock energy $1/(2r^2)-4\sqrt{2}/(3\pi r)$ from the total energies extrapolated to the thermodynamic limit. Yang \textit{et al.}~\cite{yang} tabulate the correlation energy for the bare Coulomb interaction directly.

For each of the five data sets, M and P have smaller root-mean-square (RMS) differences from the QMC energies than AMGB and R (Table~\ref{tab:qmc}). The RMS differences of M and P differ from each other by 3.4 to $13.2\,\mu\mathrm{Ha}$, although only M changes $b$.

For the two data sets in Fig.~\ref{fig:res}, the smaller RMS differences of M and P come from the point at $r=1$. There AMGB lies below the QMC energies of Refs.~\cite{adv} and \cite{yang} by 589 and $948\,\mu\mathrm{Ha}$ per electron [Figs.~\ref{fig:res}(a) and \ref{fig:res}(b)], and both M and P raise the energy by $491\,\mu\mathrm{Ha}$. Without this point the order of AMGB and M is reversed for both data sets: the RMS difference is $213\,\mu\mathrm{Ha}$ for AMGB and $240\,\mu\mathrm{Ha}$ for M in panel (a), and 75 and $86\,\mu\mathrm{Ha}$ in panel (b). Because the asymptotic term $-d\,r^2\log r$ vanishes at $r=1$, the shift there reflects the form chosen for the added term at finite density.

The comparison also depends on the density scale of the added term. Replacing $f(r)=d\,w^4t^2L$ in Eq.~\eqref{eq:m} by $\lambda^2 f(r/\lambda)$ preserves $b=b_{\rm M}$ and shifts $a_2$ by $d\log\lambda$. For $\lambda=1.5$ the RMS differences of M over all points become 496 and $344\,\mu\mathrm{Ha}$ in panels (a) and (b), compared with 230.0 and $155.6\,\mu\mathrm{Ha}$ for $\lambda=1$ (Table~\ref{tab:qmc}). The comparisons for $r\geq1$ thus depend much more on the form of the added term at finite density than on the value of $b$.

\begin{table}[tb]
\caption{Unweighted root-mean-square (RMS) differences, in $\mu\mathrm{Ha}$ per electron, between four expressions for the correlation energy and QMC energies. The columns give the source of the QMC data, the number $m$ of values of $r_s$, and the RMS differences for AMGB (column A), the reference expression (R), and the two extensions (M and P), defined in Eqs.~\eqref{eq:amgb}, \eqref{eq:ref}, \eqref{eq:m}, and \eqref{eq:p}. The last two rows use the same twist-averaged data of Ref.~\cite{gg}, extrapolated in the number of electrons $N$ with the powers $N^{-1}$ and $N^{-5/4}$.}
\label{tab:qmc}
\begin{ruledtabular}
\begin{tabular}{lrrrrr}
Source & $m$ & A & R & M & P\\
\midrule
Azadi \textit{et al.}~\cite{adv} &10&274.7&280.6&230.0&236.4\\
Yang \textit{et al.}~\cite{yang} &12&283.1&292.1&155.6&160.3\\
Drummond and Needs~\cite{dn1,dn2} &8&143.8&153.0&93.7&97.1\\
Azadi \textit{et al.}~\cite{gg}, $N^{-1}$ &4&261.2&277.8&54.6&65.2\\
Azadi \textit{et al.}~\cite{gg}, $N^{-5/4}$ &4&204.7&221.2&93.3&106.5\\
\end{tabular}
\end{ruledtabular}
\end{table}

The same energies test $v_{\rm c}$ without numerical differentiation of the QMC data. Integrating Eq.~\eqref{eq:local} between the densities $n(2)$ and $n(1)$ at $r=2$ and $r=1$ gives the mean correlation potential
\begin{equation}
 \frac{\int_{n(2)}^{n(1)}v_{\rm c}\,\mathrm dn}{n(1)-n(2)}
 =\frac{4\epsilon_{\rm c}(1)-\epsilon_{\rm c}(2)}{3}.
 \label{eq:mean}
\end{equation}
With the reported errors at $r=1$ and $r=2$ treated as independent, the right-hand side is $-0.118827(83)$ Ha for Ref.~\cite{adv} and $-0.11840(27)$ Ha for Ref.~\cite{yang}, where the numbers in parentheses are the propagated errors in the last digits. The corresponding values for AMGB, M, and P are $-0.119627$, $-0.119042$, and $-0.119051$ Ha. AMGB lies $800\,\mu\mathrm{Ha}$ below the value from Ref.~\cite{adv}, and M and P lie 215 and $224\,\mu\mathrm{Ha}$ below it. The difference of $9\,\mu\mathrm{Ha}$ between M and P is about one tenth of the smaller uncertainty. At $r=1$ itself, $v_{\rm c}$ differs by $51\,\mu\mathrm{Ha}$ between M and P.

At higher density we compare with the functional-renormalization-group (FRG) energies of Yokota and Naito~\cite{frg}, which we read from the plotted points of their Fig.~1 at $r=0.1,0.2,\ldots,0.9$. The RMS differences from this independent approximation are 1.65, 1.00, and 1.13 mHa for AMGB, M, and P. At $r=0.2$ the FRG energy lies about 1.1 mHa above M, which is about five times the difference between M and P at the same density (Sec.~\ref{sec:resolve}).

\section{Resolving the \texorpdfstring{$r_s^2\log r_s$}{rs2 log rs} term}
\label{sec:resolve}

\begin{figure}[tb]
\centering
\includegraphics[width=.97\columnwidth]{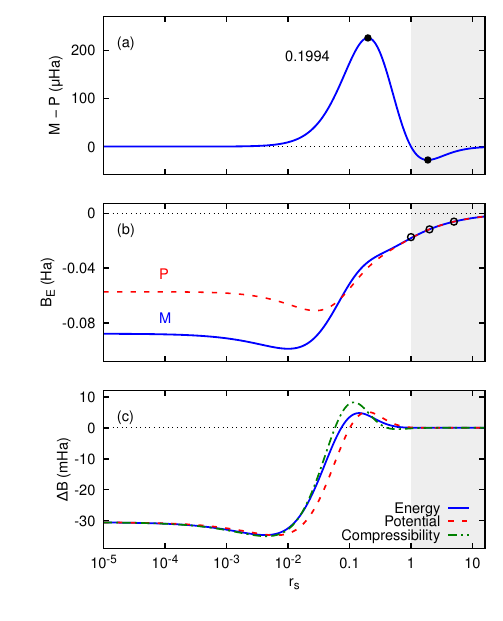}
\caption{(a) Energy difference $\Delta=\epsilon_{\rm M}-\epsilon_{\rm P}$, Eq.~\eqref{eq:diff}, as a function of $r_s$. Filled circles mark the maximum at $r_s=0.1994$, which is labeled, and the minimum at $r_s=1.879$. (b) Finite-density estimate $B_E$, Eq.~\eqref{eq:be}, for M (blue solid line) and P (red dashed line). Open circles show $B_E$ from the energies of Ref.~\cite{yang} at $r_s=1$, 2, and 5, the values for which $r_s$, $2r_s$, and $4r_s$ are all tabulated. (c) Differences $\Delta B=B^{\rm M}-B^{\rm P}$ of the estimates from the energy [$B_E$, blue solid line], the correlation potential [$B_v$, Eq.~\eqref{eq:bv}, red dashed line], and the compressibility [$B_\kappa$, Eq.~\eqref{eq:bk}, green dash-dotted line]. Dotted lines mark zero. Gray shading marks $r_s\geq1$, the range of the data in Fig.~\ref{fig:res}.}
\label{fig:diff}
\end{figure}

\paragraph*{Energy difference between the two extensions.}
The energies of M and P differ by
\begin{equation}
 \Delta(r)=\epsilon_{\rm M}-\epsilon_{\rm P}
   =d\,w^4(1-w)^2(L-kw).
 \label{eq:diff}
\end{equation}
Since $L/w=\sum_{j=0}^{\infty}w^j/(j+1)$ increases with $w$, and $w$ decreases as $r$ increases, $\Delta$ is positive for $r<1$ and negative for $r>1$. It has exactly one extremum on each side. To show this, we write $\mathrm d\Delta/\mathrm dw=d\,w^3(1-w)\,g(w)$, where
\begin{equation}
 g(w)=(4-6w)L+(1-5k)w+7kw^2.
\end{equation}
The zeros of $\Delta$ at $w=0$, $w_1$, and 1 imply at least two zeros of $g$ in the interval $0<w<1$ by Rolle's theorem. A third zero, together with $g(0)=0$, would require a zero of $g'''=-4/(1-w)^3-6/(1-w)^2$, which is negative throughout this interval. We locate the two zeros of $g$ by bisection and find a maximum of $225.54\,\mu\mathrm{Ha}$ at $r=0.19942$ and a minimum of $-27.86\,\mu\mathrm{Ha}$ at $r=1.87891$ [Fig.~\ref{fig:diff}(a)]. At $r=0.20$ the energies are $\epsilon_{\rm M}=-0.1577374$ Ha and $\epsilon_{\rm P}=-0.1579630$ Ha. Their difference is eight times the largest magnitude of $\Delta$ for $r\geq1$.

\paragraph*{Finite-density estimates for the two extensions.}
The finite-density estimates approach their limits only for $r\lesssim0.01$, far below the range $r\geq1$ of the QMC data in Fig.~\ref{fig:res} [Figs.~\ref{fig:diff}(b) and \ref{fig:diff}(c)]. The differences $B^{\rm M}-B^{\rm P}$ of the three estimates have the common limit $b_{\rm M}+C=-0.0304923$ Ha, but at $r=0.20$ all three differences are positive. The differences $\Delta B_v$ and $\Delta B_\kappa$ change sign between $r=0.2$ and $r=0.05$ and lie within 12\% of the limit at $r=0.01$ and $r=0.001$ (Table~\ref{tab:precision}). For M, $B_E$ exceeds $b_{\rm M}$ in magnitude by 12\% at $r=0.01$ and by 4\% at $r=0.001$.

We computed $v_{\rm c}$ and $q_{\rm c}$ for the four energy expressions from analytic derivatives. As a check we compared them with fourth-order finite differences in $\log r$ at 801 values of $r$ from $10^{-6}$ to $10^2$. With a step of $10^{-5}$ in quadruple precision, the maximum absolute differences were $5.1\times10^{-24}$ Ha for $v_{\rm c}$ and $5.5\times10^{-24}$ Ha for $q_{\rm c}$. We also integrated Eqs.~\eqref{eq:av1} and \eqref{eq:av2} numerically at $r=10^{-3}$, $10^{-2}$, $10^{-1}$, 1, and 10. The two sides agreed within $3\times10^{-29}$ Ha, with the boundary term $(A-a_0)/r^2$ included for AMGB.

\paragraph*{Precision requirements.}
The compressibility estimate can be written in terms of the compressibility ratio alone. From Eqs.~\eqref{eq:ratio} and \eqref{eq:bk},
\begin{equation}
 B_\kappa=\frac{U(2r)-8U(r)+7-6\sqrt{2}\,r/\pi
                +2a_{1\ell}r^3L_2}{4r^4}.
 \label{eq:bu}
\end{equation}
Equation~\eqref{eq:bu} requires $U$ at two densities and no absolute value of the chemical potential. The terms $7-6\sqrt{2}\,r/\pi$ subtract the ideal-gas and exchange contributions to $U$. Suppose that the energies have equal, independent standard errors $\sigma_E$ and that the compressibility ratios have equal, independent standard errors $\sigma_U$. The standard errors of the estimates are then
\begin{equation}
 \sigma(B_E)=\frac{\sqrt{101}\,\sigma_E}{8r^2 L_2},
 \qquad
 \sigma(B_\kappa)=\frac{\sqrt{65}\,\sigma_U}{4r^4}.
 \label{eq:noise}
\end{equation}
Table~\ref{tab:precision} lists the values of $\sigma_E$ and $\sigma_U$ for which $\sigma(B_E)$ and $\sigma(B_\kappa)$ equal the magnitude of the difference between M and P in the same estimate. Between $r=0.2$ and $r=0.01$ this value of $\sigma_E$ decreases by a factor of 50, and this value of $\sigma_U$ decreases by a factor of more than $10^4$. At $r=1$ the energies of Yang \textit{et al.}~\cite{yang} with their reported errors give $B_E=-0.01739(36)$ Ha [Fig.~\ref{fig:diff}(b)]. The values of $B_E$ for M and P differ there by $2.72\times10^{-5}$ Ha, about 8\% of this standard error, so these data do not resolve the two extensions.

\begin{table}[tb]
\caption{Finite-density estimates for the extensions M and P at five values of $r$. The columns give $r$, the energy estimate $B_E$ for M, and the differences $\Delta B_v$ and $\Delta B_\kappa$, M minus P, of the estimates from the correlation potential and the compressibility, all in Ha. The last two columns give the standard error $\sigma_E$ of each energy, in $\mu$Ha, and the dimensionless standard error $\sigma_U$ of each compressibility ratio. For these values $\sigma(B_E)$ and $\sigma(B_\kappa)$ in Eq.~\eqref{eq:noise} equal the magnitude of the difference between M and P in $B_E$ and in $B_\kappa$, respectively.}
\label{tab:precision}
\begin{ruledtabular}
\begin{tabular}{rrrrrr}
$r$ & $B_E^{\rm M}$ & $\Delta B_v$ & $\Delta B_\kappa$ & $\sigma_E$ & $\sigma_U$\\
\midrule
$0.2$ & $-0.03552$ & $0.00512$ & $0.00497$ & 89.0 & $3.94\times10^{-6}$\\
$0.1$ & $-0.05147$ & $-0.00020$ & $0.00780$ & 18.9 & $3.87\times10^{-7}$\\
$0.05$ & $-0.07464$ & $-0.01440$ & $-0.00347$ & 9.60 & $1.07\times10^{-8}$\\
$0.01$ & $-0.09867$ & $-0.03413$ & $-0.03278$ & 1.79 & $1.63\times10^{-10}$\\
$0.001$ & $-0.09107$ & $-0.03241$ & $-0.03303$ & 0.018 & $1.64\times10^{-14}$\\
\end{tabular}
\end{ruledtabular}
\end{table}

\paragraph*{A Gaussian density.}
In an inhomogeneous system the LDA integrates $\epsilon_{\rm c}$ over a range of local densities, which changes the form of the term in $b$. As an example we consider two noninteracting electrons in the ground state of a two-dimensional harmonic trap. Their density is $n(\rho)=n(0)\exp(-\rho^2/\ell_0^2)$, where $\rho$ is the distance from the center of the trap and $\ell_0$ is the oscillator length. We vary $\ell_0$ at fixed particle number $N=2$ and denote by $s=[\pi n(0)]^{-1/2}$ the value of $r_s$ at the center. The local value of $r_s$ is $r=s\exp[\rho^2/(2\ell_0^2)]$. With $r$ as the integration variable, the LDA correlation energy per electron and the density-weighted mean of the correlation potential are
\begin{align}
 \frac{E_{\rm c}^{\rm LDA}}{N}
 &=2s^2\int_s^\infty \epsilon_{\rm c}(r)\frac{\mathrm dr}{r^3},
 \label{eq:dot}\\
 \frac{1}{N}\int n v_{\rm c}\,\mathrm d^2x&=\epsilon_{\rm c}(s).
 \label{eq:dotv}
\end{align}
Equation~\eqref{eq:dotv} follows from Eq.~\eqref{eq:local} by integration by parts.

We split the integral in Eq.~\eqref{eq:dot} at a fixed small value of $r$ and use Eq.~\eqref{eq:exp} below this value. As $s\to0$ this yields
\begin{align}
 \frac{E_{\rm c}^{\rm LDA}}{N}
 ={}&a_0+2s[a_{1\ell}(\log s+1)+a_1]\nonumber\\
 &-b s^2\log^2 s+O(s^2|\log s|).
 \label{eq:dotlimit}
\end{align}
The second factor of $\log s$ arises because the term $b\,r^2\log r$ enters Eq.~\eqref{eq:dot} as the integral of $b\log r/r$ over the dense part of the profile. Equation~\eqref{eq:dotlimit} requires only that the remainder after $b\,r^2\log r$ in Eq.~\eqref{eq:exp} be $O(r^2)$. The part of the integral above the fixed value of $r$ is $O(s^2)$ if $\epsilon_{\rm c}$ is bounded at low density. The term $b\,r^2\log r$ of the uniform gas thus enters the mean potential in Eq.~\eqref{eq:dotv} with one factor of $\log s$ and the energy in Eq.~\eqref{eq:dotlimit} with two.

For $s=0.20$ the difference between M and P is $176\,\mu\mathrm{Ha}$ in the LDA correlation energy per electron and $226\,\mu\mathrm{Ha}$ in the mean potential. Both numbers compare two LDA functionals on the same fixed density. They do not describe the interacting system. In the high-density limit the exact correlation energy of two interacting electrons in a two-dimensional harmonic trap tends to $-0.2396$ Ha, that is, $-0.1198$ Ha per electron~\cite{loosdot1,loosdot2}. Equation~\eqref{eq:dotlimit} tends to $a_0=-0.1925$ Ha per electron.

\section{Conclusions}

Two direct integrations over the angles on the Fermi circle and the frequency reproduce the closed form $b_{\rm M}$ for the coefficient of $r_s^2\log r_s$ contributed by the ring series with one first-order exchange polarization insertion. The identification of $b_{\rm M}$ with the full coefficient $b$ remains conditional on hypotheses (H1) and (H2) of Ref.~\cite{imotoMellin}. The finite-density estimates of $b$ from the energy, the correlation potential, and the compressibility are related by averaging identities with positive weights. These identities hold for any $b$ and provide a check on a local functional and on its first two density derivatives. For a Gaussian density the term $b\,r_s^2\log r_s$ of the uniform gas enters the mean correlation potential with one factor of $\log s$ and the LDA correlation energy with two.

Two extensions of the AMGB interpolation, one with $b=b_{\rm M}$ and one with the original $b$, differ by at most $28\,\mu\mathrm{Ha}$ per electron for $r_s\geq1$, and the comparisons with QMC energies in Sec.~\ref{sec:models} do not distinguish them. Near $r_s=0.2$ they differ by $226\,\mu\mathrm{Ha}$, and a calculation at this density with a smaller uncertainty would distinguish them. Such a calculation would not determine $b$ itself, because the finite-density estimates at this density are far from their limits. Determining $b$ requires a sequence of densities that approaches the limit $r_s\to0$. For a fixed statistical uncertainty in $b$, the absolute errors allowed in the energy and in the compressibility ratio scale as $r_s^2$ and $r_s^4$, respectively.

\begin{acknowledgments}
OpenAI ChatGPT with Codex was used to write and run the numerical programs. The numerical results are tested by the comparisons reported in Sec.~\ref{sec:mellin} (Fig.~\ref{fig:angle}) and Sec.~\ref{sec:resolve}. Claude (Anthropic) was used to edit the English text and to search the literature. The author takes responsibility for the content of the manuscript.
\end{acknowledgments}

\section*{Data availability}
Input data are from Refs.~\cite{adv,yang,gg,frg,dn1,dn2}. Code and derived data are available from the author upon reasonable request.

\end{document}